\documentclass[11pt]{article}
\newif\ifmralncs
\newif\ifmraanonymous
\newif\ifmraappendixproofs
\mralncsfalse
\mraanonymousfalse
\mraappendixproofsfalse %
\usepackage{amsmath,amssymb,mathtools}
\ifmralncs
\else
  \usepackage[margin=1in]{geometry}
  \usepackage{amsthm}
\fi
\usepackage{aliascnt}
\usepackage[ruled,linesnumbered]{algorithm2e}
\usepackage{booktabs,enumitem,microtype,xcolor}
\usepackage{xparse}

\ifmralncs
  \makeatletter
  \newcommand{\mraCiteAuthor}[2]{\@namedef{mra@citeauthor@#1}{#2}}
 \DeclareRobustCommand{\citet}{%
  \@ifstar{\mra@citet}{\mra@citet}%
}
\newcommand{\mra@citet}[2][]{%
  \ifcsname mra@citeauthor@#2\endcsname%
    \csname mra@citeauthor@#2\endcsname~%
  \else%
    \PackageError{mra-citations}{Missing short authors for '#2'}%
      {Add an mraCiteAuthor entry in tex/mra-preamble.tex.}%
  \fi%
  \if\relax\detokenize{#1}\relax
    \cite{#2}%
  \else
    \cite[#1]{#2}%
  \fi%
}
  \DeclareRobustCommand{\citep}[2][]{%
    \if\relax\detokenize{#1}\relax\cite{#2}\else\cite[#1]{#2}\fi%
  }
  \makeatother
  \mraCiteAuthor{SchulzWeismantel2002}{Schulz and Weismantel}
  \mraCiteAuthor{LeBodic2018}{Le Bodic et~al.}
  \mraCiteAuthor{DezaPokuttaApproxMRAWorking}{Deza and Pokutta}
  \mraCiteAuthor{SchulzWeismantelZiegler1995}{Schulz et~al.}
  \mraCiteAuthor{DezaPokuttaPournin2024}{Deza et~al.}
  \mraCiteAuthor{DeLoeraKaferSanita2019}{De Loera et~al.}
  \mraCiteAuthor{BlackDeLoeraKaferSanita2025}{Black et~al.}
  \mraCiteAuthor{FrankTardos1987}{Frank and Tardos}
  \mraCiteAuthor{Chubanov2021}{Chubanov}
  \mraCiteAuthor{Naddef1989}{Naddef}
  \mraCiteAuthor{KleeMinty1972}{Klee and Minty}
  \mraCiteAuthor{GoldfarbSit1979}{Goldfarb and Sit}
  \mraCiteAuthor{Black2026Exponential}{Black}
  \mraCiteAuthor{DeLoeraHemmeckeLee2015}{De Loera et~al.}
  \mraCiteAuthor{KukharenkoSanita2026}{Kukharenko and Sanit{\`a}}
\else
  \usepackage[round,authoryear]{natbib}
\fi

\usepackage{thmtools,thm-restate}
\usepackage[colorlinks=true,linkcolor=blue!55!black,citecolor=blue!55!black,urlcolor=blue!55!black]{hyperref}
\ifmralncs
  \providecommand{\doi}[1]{\url{https://doi.org/#1}}
\else
  \DeclareRobustCommand{\doi}[1]{%
    doi: \href{https://doi.org/\detokenize{#1}}{{\urlstyle{rm}\nolinkurl{#1}}}%
  }
\fi
\usepackage[capitalise,noabbrev,nameinlink]{cleveref}
\crefname{algocf}{Algorithm}{Algorithms}
\Crefname{algocf}{Algorithm}{Algorithms}

\ifmralncs
\else
  \newtheorem{theorem}{Theorem}[section]
  
  \newtheorem{proposition}[theorem]{Proposition}
  
  \theoremstyle{definition}

  \theoremstyle{remark}
  \newtheorem{remark}[theorem]{Remark}
\fi
\crefname{theorem}{Theorem}{Theorems}
\Crefname{theorem}{Theorem}{Theorems}
\crefname{lemma}{Lemma}{Lemmas}
\Crefname{lemma}{Lemma}{Lemmas}
\crefname{proposition}{Proposition}{Propositions}
\Crefname{proposition}{Proposition}{Propositions}
\crefname{corollary}{Corollary}{Corollaries}
\Crefname{corollary}{Corollary}{Corollaries}
\crefname{definition}{Definition}{Definitions}
\Crefname{definition}{Definition}{Definitions}
\crefname{example}{Example}{Examples}
\Crefname{example}{Example}{Examples}
\crefname{remark}{Remark}{Remarks}
\Crefname{remark}{Remark}{Remarks}
\makeatletter
\let\mra@deferredproofs\@empty
\newif\ifmra@proofsprinted

\newcommand{\mra@printproof}[1]{%
  \subsection{\texorpdfstring{Proof of \cref{thmt@@#1}}{Proof of #1}}%
  \label{app:proof-#1}%
  \csname #1\endcsname*%
  \begin{proof}%
    \csname mra@proof@#1\endcsname%
  \end{proof}%
}

\NewDocumentEnvironment{appendixproof}{m +b}{%
  \ifcsname thmt@stored@#1\endcsname%
    \ifcsname mra@proof@#1\endcsname%
      \PackageError{mra-proof-routing}{Duplicate proof identifier '#1'}%
        {Use a different restatable name for each statement and proof.}%
    \else%
      \expandafter\gdef\csname mra@proof@#1\endcsname{#2}%
      \ifmraappendixproofs%
        \ifmra@proofsprinted%
          \PackageError{mra-proof-routing}{Proof '#1' follows the appendix flush}%
            {Place all appendixproof environments before mraprintappendixproofs.}%
        \else%
          \g@addto@macro\mra@deferredproofs{\mra@printproof{#1}}%
          \par\noindent\emph{The proof appears in Appendix~\ref{app:proof-#1}.}\par%
        \fi%
      \else%
        \begin{proof}#2\end{proof}%
      \fi%
    \fi%
  \else%
    \PackageError{mra-proof-routing}{No restatable statement named '#1'}%
      {Wrap the statement in a restatable environment with this name first.}%
  \fi%
}{}

\newcommand{\mraprintappendixproofs}{%
  \ifmra@proofsprinted%
    \PackageError{mra-proof-routing}{Deferred proofs already printed}%
      {Call mraprintappendixproofs exactly once, after appendix.}%
  \else%
    \global\mra@proofsprintedtrue%
    \ifx\mra@deferredproofs\@empty\else%
      \section{Deferred proofs}\label{app:deferred-proofs}%
      \mra@deferredproofs%
      \global\let\mra@deferredproofs\@empty%
    \fi%
  \fi%
}

\AtEndDocument{%
  \ifx\mra@deferredproofs\@empty\else%
    \PackageError{mra-proof-routing}{Deferred proofs were not printed}%
      {Call mraprintappendixproofs in the appendix; do not omit full proofs.}%
  \fi%
}
\makeatother

\newcommand{\R}{\mathbb R}

\newcommand{\norm}[1]{\left\lVert #1\right\rVert}

\title{Tighter Bounds for Maximum-Ratio Augmentation}
\ifmraanonymous
  \author{Anonymous submission}
  \hypersetup{pdfauthor={}}
\else
  \ifmralncs
    \author{Antoine Deza \and Sebastian Pokutta}
  \else
    \author{Antoine Deza\thanks{McMaster University, Hamilton, Ontario, Canada.
      \texttt{deza@mcmaster.ca}} \and
      Sebastian Pokutta\thanks{Institute of Mathematics, Technische Universit\"at Berlin and
      Zuse Institute Berlin, Germany. \texttt{pokutta@zib.de}}}
  \fi
  \hypersetup{pdfauthor={Antoine Deza and Sebastian Pokutta}}
\fi
\hypersetup{pdftitle={Maximum-Ratio Augmentation on 0/1-polytopes}}
\ifmralncs
  \titlerunning{Maximum-Ratio Augmentation on 0/1-polytopes}
  \ifmraanonymous
    \authorrunning{Anonymous submission}
  \else
    \authorrunning{A. Deza and S. Pokutta}
  \fi
  \institute{} %
\else
  \date{December 11, 2026}
\fi
\begin{document}
\maketitle

\begin{abstract}
We study maximum-ratio augmentation (MRA) for $\max\{c\cdot x:x\in S\}$, where $S\subseteq\{0,1\}^n$. We construct instances requiring at least $n^{3/2}/128$ augmentations, providing the first superlinear lower bound for MRA. We then narrow the gap by showing that MRA makes at most $3n^2\ln n/2$ augmentations for $n\ge2$, improving the $O(n^4)$ upper bound obtained by combining the results of Schulz and Weismantel (2002) and Le Bodic, Pavelka, Pfetsch, and Pokutta (2018) with Frank–Tardos (1987) coefficient reduction. We show similar bounds for approximate MRA with an augmentation oracle.
\ifmralncs
\fi
\end{abstract}

\section{Introduction}
We consider \(\max\{c\cdot x:x\in S\}\), where
\(S\subseteq\{0,1\}^n\) and nonzero
\(c\in\R^n\). Given a suboptimal \(x^t\in S\),
\emph{maximum-ratio augmentation} (MRA) chooses a point
\(x^{t+1}\in S\setminus\{x^t\}\) maximizing
\begin{equation}\label{eq:ratio}
\frac{c\cdot(x^{t+1}-x^t)}{\norm{x^{t+1}-x^t}_1},
\end{equation}
and augments only if this maximum is positive. The denominator is the
number of coordinates changed, so the rule compares improvement per
changed coordinate.
Before showing that MRA may require at least $n^{3/2}/128$ augmentations but no more than $3n^2\ln n/2$ for $n\ge2$, we recall earlier results.

The approximate-MRA algorithm of \citet*{SchulzWeismantel2002},
developed further by \citet*{LeBodic2018}, permits any
augmentation satisfying the current threshold. Their analysis
also bounds oracle queries, including unsuccessful ones, whereas
we bound the number of augmentations.
\citet*{DezaPokuttaPournin2024} distinguish augmentations from parameter halvings: they give an instance requiring
$n$ augmentations and at least $\log_2\norm c_\infty+1$ halvings, even with early stopping. 
Frank--Tardos preprocessing, used in \citet*{SchulzWeismantelZiegler1995}, combined with the MRA analysis of \citet*{SchulzWeismantel2002}, gives an \(O(n^4)\) upper bound, see also \citet*{LeBodic2018}.

\citet*{DeLoeraKaferSanita2019} establish strong
polynomiality of $\ell_1$-steepest-descent walks on $0/1$-polytopes.
At a suboptimal vertex, a maximum augmentation ratio
is attained along an edge \citep*{DeLoeraKaferSanita2019}.
\citet*{BlackDeLoeraKaferSanita2025}
introduce the True Steepest-Edge rule, whose nondegenerate
pivots follow globally $\ell_1$-steepest edges.
Consequently, the $3n^2\ln n/2$ upper bound applies
to nondegenerate True Steepest-Edge walks on $0/1$-polytopes for $n\ge2$.
\ifmraanonymous\else
A Lean~4 formalization of the main bounds is available on the
\href{https://lemmata.iol.berlin/abs/2612.00033}{Lemmata Repository (2612.00033)}.
\fi

\section{Maximum-Ratio Augmentation}\label{sec:mra}
\subsection{Maximum-ratio augmentation algorithm}
The maximum-ratio augmentation algorithm is defined as follows. Extend the ratio in \eqref{eq:ratio} to all \(x,y\in S\) by setting
\[
 r(x;y)=
 \begin{cases}
\dfrac{c\cdot(x-y)}{\norm{x-y}_1} &\text{for }x\ne y,\\
0 &\text{for }x=y.
 \end{cases}
\]
Given \(x^t\in S\), choose \(x^{t+1}\in\operatorname*{arg\,max}_{w\in S}r(w;x^t)\),
taking \(x^{t+1}=x^t\) whenever \(x^t\) is a ratio maximizer. If \(x^{t+1}=x^t\), stop;
otherwise replace \(x^t\) by \(x^{t+1}\). An \emph{augmentation} is an actual change of \(x^t\).
Since every augmentation strictly increases \(c\cdot x\)
and \(S\) is finite, the MRA algorithm terminates at an optimal point.

\begin{algorithm}[htbp]
\caption{Maximum-Ratio Augmentation (MRA)}
\label{alg:mra}
\KwIn{\(S\subseteq\{0,1\}^n\), \(c\in\R^n\), and \(x^0\in S\).}
\KwOut{A point maximizing \(c\cdot x\) over \(S\).}
\(\tilde{x}\leftarrow x^0\)\;
\While{true}{
Choose \(x\in\operatorname*{arg\,max}_{w\in S}r(w;\tilde{x})\),
taking \(x=\tilde{x}\) whenever \(\tilde{x}\) is a ratio maximizer\;
\If{\(x=\tilde{x}\)}{\Return \(\tilde{x}\)\;}
\(\tilde{x}\leftarrow x\)\tcp*{one augmentation}
}
\end{algorithm}

\subsection{A linear optimization oracle for MRA sequences}
A sequence $s=(x^0,\ldots,x^k)$ of distinct points
in $\{0,1\}^n$ is an MRA sequence 
for some objective vector $c\in\R^n$ if and only if
the following linear optimization problem is feasible:
\[
\begin{array}{lll}
(\mathrm{LO}_s)\qquad
\text{minimize} & 0 \\[2mm]
c\cdot(x^{i+1}-x^i)\ge 1
& \text{for }0\le i<k,\\[1mm]
c\cdot\bigl(
\norm{x^j-x^i}_1(x^{i+1}-x^i)
-\norm{x^{i+1}-x^i}_1(x^j-x^i)
\bigr)\ge 0
& \text{for }0\le i<j-1\le k-1
\end{array}
\]
The first $k$ inequalities ensure strictly positive
objective improvement at each step. The condition
$c\cdot(x^{i+1}-x^i)>0$ can be replaced by
$c\cdot(x^{i+1}-x^i)\ge 1$, since $c$ can be
multiplied by a positive scalar. 
The remaining $\binom{k}{2}$ inequalities ensure that $x^{i+1}$
maximizes the augmentation ratio among $x^j$
with $j\ge i+2$. For $j\le i$, we have
$c\cdot(x^j-x^i)\le 0$, whereas $c\cdot(x^{i+1}-x^i)>0$.
Thus, $x^j$ cannot maximize the augmentation ratio at $x^i$. 

Testing the feasibility of $\mathrm{LO}_s$
for all sequences of distinct points in $\{0,1\}^n$
allows us to determine the maximum number $A(n)$
of MRA augmentations. The number of sequences
to consider can be substantially reduced by
exploiting symmetries of the $0/1$ cube and
necessary conditions for the feasibility of $\mathrm{LO}_s$, as follows:

\begin{enumerate}
\item[\((i)\)] $x^0=(0,\ldots,0)$,
\item[\((ii)\)] 
for $1\le i<n$ and $1\le j\le k$, \(x_i^j\le x_{i+1}^j\) if \(x_i^h=x_{i+1}^h\) for all \(h<j\),
\item[\((iii)\)]
 for \(0\le i<j-1\),
\( \norm{x^j-x^i}_1> \norm{x^{i+1}-x^i}_1\), 
\item[\((iv)\)] if $(x^0,\ldots,x^k)$ is feasible, then
$(x^0,\ldots,x^{k-1})$ is feasible.
\end{enumerate}
Conditions $(i)$ and $(ii)$ follow from the symmetries of the $[0,1]^n$ cube.
Condition $(iii)$ follows from $c\cdot x^j>c\cdot x^{i+1}$,
since otherwise $x^j$ would have a larger augmentation ratio than $x^{i+1}$ at $x^i$.
Condition $(iv)$ follows because removing the last point of $s$ only removes constraints from $(\mathrm{LO}_s)$.
Hence, all feasible sequences with $k$ augmentations can be generated recursively from those with $k-1$ augmentations.
In particular, if no sequence with $k+1$ augmentations is feasible, then $A(n)\le k$. 
We have $A(1)=1$, and this linear optimization oracle allows
for the determination of $A(n)$ for $2\le n\le7$. See Table~\ref{tab:small-mra} for sequences achieving $A(n)$ and associated objective vectors.

\begin{table}[htbp]
\centering
\caption{Sequences achieving the maximum number
of MRA augmentations}
\label{tab:small-mra}
\[
\begin{array}{c|c|l|l}
n & A(n) & x^0,x^1,\ldots,x^{A(n)} & c \\
\hline
2 & 2 &
00,01,11 &
(1,2)\\[2pt]
3 & 3 &
000,001,011,111 &
(1,2,3)\\[2pt]
4 & 4 &
0000,0001,0011,0111,1110 &
(4,1,2,3)\\[2pt]
5 & 6 &
00000,00001,00011,00111,
01110,11110,11101
&
(1,13,3,7,8)\\[2pt]
6 & 8 &
000000,000001,000011,000111,001111,
011110,111010,111001,110101
&
(13,27,8,9,17,19)\\[2pt]
7 & 11 &
\texttt{0000000},\texttt{1000000},\texttt{1100000},
\texttt{1110000},\texttt{1111000},\texttt{1111100},\texttt{0110110} &
(1042,1033,538, \\[1pt]
 & &
\texttt{0100111},\texttt{0101011},
\texttt{1001011},\texttt{1010011},\texttt{0011111} &
535,508,1941,619)
\end{array}
\]
\end{table}

\noindent
The linear optimization oracle can be used as a heuristic to find sequences with a large number of MRA augmentations; that is, to provide lower bounds on $A(n)$. 
For instance, consider 
 $\sigma=(x^0,\ldots,x^{17})$ where
\[
\begin{array}{cl@{\enspace}cl@{\enspace}cl@{\enspace}cl@{\enspace}cl}
x^0&=\texttt{0000000000}&
x^4&=\texttt{0001001101}&
x^8&=\texttt{0011110111}&
x^{12}&=\texttt{0110111011}&
x^{16}&=\texttt{1101101011}\\
x^1&=\texttt{0000000001}&
x^5&=\texttt{0001011101}&
x^9&=\texttt{0011101111}&
x^{13}&=\texttt{0111111001}&
x^{17}&=\texttt{1100010111}\\
x^2&=\texttt{0000000101}&
x^6&=\texttt{0001111101}&
x^{10}&=\texttt{0111101110}&
x^{14}&=\texttt{0111010011}&&\\
x^3&=\texttt{0001000101}&
x^7&=\texttt{0001110111}&
x^{11}&=\texttt{0110100111}&
x^{15}&=\texttt{0101001011}&&
\end{array}
\]
One can check that 
\(\gamma=(-33875, 200358, 6786, 115623, 33876,74878, 81671, 156293, 115572, 198315) \) is feasible for $\mathrm{LO}_{\sigma}$, and thus $A(10)\ge17$. 
Since the first coordinate of each of $x^0,\ldots,x^{15}$ is zero, the 16 points
obtained by deleting this coordinate give a sequence of $15$ augmentations in dimension nine with associated objective vector obtained by deleting the first coordinate of ${\gamma}$. Thus $A(9)\ge15$. Similarly, deleting the first and tenth coordinates of ${\gamma}$ and of $x^1,\ldots,x^9,x^{11},\ldots,x^{15}$ gives a sequence of $13$ augmentations in dimension eight. Thus $A(8)\ge13$.
For all these sequences and their associated objective vectors,
the last $\binom{k}{2}$ inequalities of $(\mathrm{LO}_s)$ are strict. 
Thus, starting at $x^0$, MRA iterates through the corresponding sequence regardless of tie-breaking.

\subsection{A $3n/2$ lower bound for $n \ge 10$}
\begin{proposition}\label{lem:productsN}
If there exists an MRA sequence of $T$ augmentations over $S\subseteq\{0,1\}^n$ 
and an MRA sequence of $\bar T$ augmentations over $\bar S\subseteq\{0,1\}^{\bar n}$, 
then there exists an MRA sequence of $T+\bar T$ augmentations over $S\times\bar S$. 
Thus, $A(n+\bar n)\ge A(n)+A(\bar n)$.
If both sequences have unique maximum-ratio augmentations at every step, then so does the resulting sequence over $S\times\bar S$.
\end{proposition}
\begin{proof}
Let $x^0,\ldots,x^T$ and
$\bar x^0,\ldots,\bar x^{\bar T}$ be the two sequences,
with objective vectors $c$ and $\bar c$, respectively.
For $x\ne y$ in $S$ and $\bar x\ne\bar y$ in $\bar S$,
we have
\[
\frac{c\cdot(y-x)+\bar c\cdot(\bar y-\bar x)}
{\norm{y-x}_1+\norm{\bar y-\bar x}_1}
\le
\max\left\{
\frac{c\cdot(y-x)}{\norm{y-x}_1},
\frac{\bar c\cdot(\bar y-\bar x)}
{\norm{\bar y-\bar x}_1}
\right\}.
\]
Thus, a maximum-ratio augmentation in $S\times\bar S$ can always be obtained by
changing only $x$ or only $\bar x$. Extend both sequences to optimality if necessary.
Starting from $(x^0,\bar x^0)$, compare the maximum augmentation ratios in $S$ at
$x^i$ and in $\bar S$ at $\bar x^j$, and augment to $(x^{i+1},\bar x^j)$
if the former is larger, or to $(x^i,\bar x^{j+1})$ otherwise. 
This gives at least $T+\bar T$ augmentations.

If both sequences have unique maximum-ratio augmentations, their maximum ratios strictly decrease. 
We can therefore choose $\lambda>0$ so that the first $T+\bar T$ augmentations occur before either sequence continues, and no positive maximum ratios coincide.
Thus, these augmentations are unique for $(c,\lambda\bar c)$.
\end{proof}
\begin{proposition}\label{cor:linear-lower}
For \(n\ge 10\), there exists an instance on which MRA makes at least $3n/2$ augmentations.
\end{proposition}
\begin{proof}
Note that $A(r)\ge 3r/2-2$ for $r\le10$.
Write $n=10q+r$ where $0\le r<10$ and $A(0)=0$. By \cref{lem:productsN}
\(
A(n)\ge17q+A(r)
\ge17q+3r/2-2\ge 3n/2 
\).
Note that the objective vector $c$ of the instance
obtained by Cartesian products satisfies
$\norm c_\infty <2^{18}$.
\end{proof}

\section{Superlinear lower bounds}\label{sec:lower}

\subsection{A parametrized sequence}
Consider the sequence $s_m=(x^0,\ldots,x^{T_m})$ with $T_m=90m^3-3m$ in dimension
$n_m=90m^2+\lfloor\log_2m\rfloor+1$ defined as follows. Items~$(i)$--$(iii)$ define $x^i$
for $i$ a multiple of $3m$; items~$(iv)$--$(v)$ extend this definition to all $i$;
and item~$(vi)$ defines $c_m$.

\begin{enumerate}
\item[$(i)$]
\[
\epsilon_j^i=e_0\!\left(\sum_{k=0}^{d-1}
e_k\bigl((a_i+b_i u_j)\bmod p\bigr)e_k(j)\right)
\qquad\text{for }0\le i,j<15m^2
\]
where $p$ is the smallest prime such that $15m^2<p^2$, $d=\lceil\log_2 p\rceil$, 
$a_i=\left\lfloor\frac{i}{p}\right\rfloor, b_i=i\bmod p,u_j=\left\lfloor\frac{j}{2^d}\right\rfloor$,
and $e_k(z)$ is the $k$-th binary digit of $z$, so $z=\sum_{k\ge0}e_k(z)2^k$

\item[$(ii)$]
\[
y_j^{\mu}=
\begin{cases}
(\epsilon_j^i,\epsilon_j^i) 		&\mu=2i\\
(1-\epsilon_j^i,\epsilon_j^i) 	&\mu=2i+1
\end{cases}
\qquad\text{for }0\le i,j<15m^2
\]

\item[$(iii)$]
\[
x^{3m\mu}=\Bigl(y^{\mu},\mathbf0_{60m^2-2\mu},e_0(m),\ldots,e_{\lfloor\log_2m\rfloor}(m),\mathbf0_{2\mu}\Bigr)
\qquad\text{for }0\le\mu<30m^2
\]

\item[$(iv)$]
\[
y_j^{\mu}(\lambda)=
\begin{cases}
y_j^{\mu+1}	&j<\lambda\\
y_j^{\mu}		&j\ge\lambda
\end{cases}
\qquad\text{for }0\le\mu<30m^2-1,\ 0\le\lambda\le15m^2,\ 0\le j<15m^2
\]

\item[$(v)$]
\begin{equation}\label{eq:arithmetic-points}
x^{3m\mu+t}=\Bigl(y^{\mu}(r_t),\mathbf0_{60m^2-2-2\mu},
 e_0(4m-t),\ldots,e_{\lfloor\log_2m\rfloor+2}(4m-t),
 \mathbf0_{2\mu}\Bigr)
\end{equation}
for $0\le\mu<30m^2-1$ and $0\le t\le3m$, where $r_t=t(2m+t)+\sum_{k\ge0}\bigl(e_k(m)-e_k(4m-t)\bigr)$.
Since $r_0=0$, $r_{3m}=15m^2$, $e_0(4m)=e_1(4m)=0$, and $e_k(4m)=e_{k-2}(m)$ for $k\ge2$,
Item~$(v)$ generalizes the definition of $x^i$ in item~$(iii)$ to all $i$.

\item[$(vi)$]
\begin{equation}\label{eq:arithmetic-objective}
c_m=(\mathbf0_{30m^2},-1,-2,-4,\ldots,-2^{60m^2+\lfloor\log_2m\rfloor}).
\end{equation}
\end{enumerate}

\begin{theorem}\label{thm:lower}
For $m\ge12$, $s_m$ is an MRA sequence
with associated objective $c_m$.
\end{theorem}
\begin{proof}
We verify that $c_m$ is feasible for $(\mathrm{LO}_{s_m})$
in three steps. Step 1 shows that
$c_m\cdot(x^{i+1}-x^i)\ge1$ for $0\le i<T_m$.
Step 2 bounds $\norm{x^j-x^i}_1$ for
$3m\mu\le i<j\le3m(\mu+1)$, with an exact formula
when $j=i+1$. Step 3 verifies the remaining $\binom{T_m}{2}$ inequalities of $(\mathrm{LO}_{s_m})$.

\medskip
\noindent\textbf{Step 1.}
The first $30m^2$ coordinates of $c_m$ are zero, while the next
$60m^2-2-2\mu$ and the last $2\mu$ coordinates of $x^{3m\mu+t}$
are zero. Thus,
\[
\begin{aligned}
c_m\cdot x^{3m\mu+t}
&=-\sum_{k=0}^{\lfloor\log_2m\rfloor+2}
2^{60m^2-2-2\mu+k}e_k(4m-t)=-(4m-t)4^{30m^2-1-\mu}
\end{aligned}
\]
Therefore,
\begin{equation}\label{eq:arithmetic-increase}
c_m\cdot(x^{3m\mu+t+1}-x^{3m\mu+t})=4^{30m^2-1-\mu} \qquad\text{for }0\le t<3m.
\end{equation}
Thus, the first $T_m$ inequalities of $(\mathrm{LO}_{s_m})$ are satisfied,
as $c_m\cdot(x^{i+1}-x^i)\ge1$ for $0\le i<T_m$.

\medskip
\noindent\textbf{Step 2.}
For $0\le t_1<t_2\le3m$, item~$(v)$ gives
\[
\begin{aligned}
\norm{x^{3m\mu+t_2}-x^{3m\mu+t_1}}_1
&=\norm{y^\mu(r_{t_2})-y^\mu(r_{t_1})}_1
 +\sum_{k\ge0}|e_k(4m-t_2)-e_k(4m-t_1)|.
\end{aligned}
\]
We first show that $\norm{y^\mu(r_{t_2})-y^\mu(r_{t_1})}_1=(t_2-t_1)(2m+t_1+t_2) +\sum_{k\ge0}\bigl(e_k(4m-t_1)-e_k(4m-t_2)\bigr)$.\\

\noindent
Since $y_j^\mu$ and $y_j^{\mu+1}$ differ in exactly one
coordinate, $y^\mu(r_{t_1})$ and $y^\mu(r_{t_2})$ differ in exactly
$|r_{t_2}-r_{t_1}|$ coordinates; that is, 
$\norm{y^{\mu}(r_{t_2})-y^{\mu}(r_{t_1})}_1=|r_{t_2}-r_{t_1}|.$
Note then that $r_t$ is strictly increasing as 
\[
r_{t+1}-r_t
=2m+2t+1+\sum_{k\ge0} \bigl(e_k(4m-t)-e_k(4m-t-1)\bigr)
\ge 2m+2-\lfloor\log_2(4m)\rfloor >m.
\]
Thus, by definition of $r_t$, 
$\norm{y^\mu(r_{t_2})-y^\mu(r_{t_1})}_1=(t_2-t_1)(2m+t_1+t_2) +\sum_{k\ge0}\bigl(e_k(4m-t_1)-e_k(4m-t_2)\bigr)$.\\

\noindent
Consequently, $\norm{x^{3m\mu+t_2}-x^{3m\mu+t_1}}_1$ is equal to
\[
\begin{aligned}
(t_2-t_1)(2m+t_1+t_2)
+\sum_{k\ge0}\bigl(e_k(4m-t_1)-e_k(4m-t_2)
+|e_k(4m-t_1)-e_k(4m-t_2)|\bigr).
\end{aligned}
\]
Each summand $e_k(4m-t_1)-e_k(4m-t_2)+|e_k(4m-t_1)-e_k(4m-t_2)|$
equals $0$ or $2$, and at least one equals $2$ since $4m-t_2<4m-t_1$.
Thus, 
\begin{equation}\label{eq:within-distance}
\norm{x^{3m\mu+t_2}-x^{3m\mu+t_1}}_1
\ge (t_2-t_1)(2m+t_1+t_2)+2.
\end{equation}
When $t_2=t_1+1$, exactly one summand equals $2$. Thus,
\begin{equation}\label{eq:arithmetic-steps}
\norm{x^{3m\mu+t+1}-x^{3m\mu+t}}_1=2m+3+2t.
\end{equation}

\medskip
\noindent\textbf{Step 3.}
The remaining inequalities of $(\mathrm{LO}_{s_m})$ are
\[
 c_m\cdot\Bigl(\norm{x^j-x^i}_1(x^{i+1}-x^i)
 -\norm{x^{i+1}-x^i}_1(x^j-x^i)\Bigr)\ge0
 \qquad\text{for }1\le i+1<j \le T_m.
\]
Write $i=3m\mu+t$ and $j=3m\bar\mu+\bar t$,
with $0\le t<3m$ and $1\le\bar t\le3m$.
By Step~1,
\[
 c_m\cdot(x^{3m\bar\mu+\bar t}-x^{3m\mu+t})
 =\bigl(4m-t-4^{\mu-\bar\mu}(4m-\bar t)\bigr)4^{30m^2-1-\mu}.
\]
By \eqref{eq:arithmetic-increase} and \eqref{eq:arithmetic-steps},
verifying the remaining inequalities of $(\mathrm{LO}_{s_m})$
amounts to proving
\begin{equation}\label{eq:arithmetic-comparison}
\norm{x^{3m\bar\mu+\bar t}-x^{3m\mu+t}}_1
\ge(2m+3+2t)\bigl(4m-t-4^{\mu-\bar\mu}(4m-\bar t)\bigr).
\end{equation}

\noindent\emph{(3.a) Assume $\bar\mu=\mu$.}
In this case, \eqref{eq:arithmetic-comparison} becomes
\[
\norm{x^{3m\mu+\bar t}-x^{3m\mu+t}}_1
\ge(\bar t-t)(2m+3+2t).
\]
Since $i+1<j$ is equivalent to $\bar t-t\ge2$,
\eqref{eq:within-distance} gives
\[
\begin{aligned}
\norm{x^{3m\mu+\bar t}-x^{3m\mu+t}}_1 &\ge(\bar t-t)(2m+t+\bar t)+2 &\ge(\bar t-t)(2m+3+2t),
\end{aligned}
\]
as required.

\noindent\emph{(3.b) Assume $\bar\mu=\mu+1$ and $\bar t\le t$.}
In this case, \eqref{eq:arithmetic-comparison} becomes
\[
\norm{x^{3m(\mu+1)+\bar t}-x^{3m\mu+t}}_1
\ge\left(3m-t+\frac{\bar t}{4}\right)(2m+3+2t).
\]
Since $\bar t\le t$ and $r_t$ is increasing, $r_{\bar t}\le r_t$.
By items~$(ii)$ and $(iv)$,
\[
\norm{y_{\bar j}^{\mu+1}(r_{\bar t})-y_{\bar j}^\mu(r_t)}_1
=
\begin{cases}
0 & r_{\bar t}\le\bar j<r_t,\\
1 & \text{otherwise}.
\end{cases}
\]
Since $\sum_{k\ge0}e_k(z)=\sum_{k\ge0}e_k(4z)$, the definition of $r_t$ gives
\[
\begin{aligned}
\norm{x^{3m(\mu+1)+\bar t}-x^{3m\mu+t}}_1
=\norm{y^{\mu+1}(r_{\bar t})-y^\mu(r_t)}_1+\sum_{k\ge0}|e_k(4(4m-t))-e_k(4m-\bar t)|\\
=15m^2-(r_t-r_{\bar t})+\sum_{k\ge0}|e_k(4(4m-t))-e_k(4m-\bar t)|\\
=15m^2-(t-\bar t)(2m+t+\bar t)+\sum_{k\ge0}\bigl(e_k(4(4m-t))-e_k(4m-\bar t)+|e_k(4(4m-t))-e_k(4m-\bar t)|\bigr).
\end{aligned}
\]
Each summand equals $0$ or $2$, and at least one equals $2$
since $4(4m-t)>4m-\bar t$.
Thus,
\[
\norm{x^{3m(\mu+1)+\bar t}-x^{3m\mu+t}}_1
\ge 15m^2-(t-\bar t)(2m+t+\bar t)+2.
\]
Since $1\le\bar t\le t<3m$,
\[
\begin{aligned}
&15m^2-(t-\bar t)(2m+t+\bar t)+2-\left(3m-t+\frac{\bar t}{4}\right)(2m+3+2t)\\
&=(3m-t-1)(3m-t-2)+\frac{\bar t}{4}(6m-2t+4\bar t-3) >0,
\end{aligned}
\]
as required.

\noindent\emph{(3.c) Assume $\bar\mu=\mu+1$ and $\bar t>t$, or $\bar\mu\ge\mu+2$.}
By item~$(ii)$,
\[
\norm{y_{\bar j}^{2i}-y_{\bar j}^{2i'+1}}_1=1,
\qquad
\norm{y_{\bar j}^{2i}-y_{\bar j}^{2i'}}_1
=\norm{y_{\bar j}^{2i+1}-y_{\bar j}^{2i'+1}}_1
=1-(-1)^{\epsilon_{\bar j}^i+\epsilon_{\bar j}^{i'}}.
\]
By item~$(iv)$,
\[
y_{\bar j}^\mu(r_t)=y_{\bar j}^{\mu+\mathbf{1}_{\bar j<r_t}},
\qquad
y_{\bar j}^{\bar\mu}(r_{\bar t})
=y_{\bar j}^{\bar\mu+\mathbf{1}_{\bar j<r_{\bar t}}}.
\]
Since $\bar\mu\ge\mu+2$ or $r_t<r_{\bar t}$,
we have $\mu+\mathbf{1}_{\bar j<r_t}
<\bar\mu+\mathbf{1}_{\bar j<r_{\bar t}}$
for every $\bar j$.
The congruence
$\mu+\mathbf{1}_{\bar j<r_t}
\equiv\bar\mu+\mathbf{1}_{\bar j<r_{\bar t}}\pmod2
$
holds precisely for
\[
\begin{cases}
\bar j<\min\{r_t,r_{\bar t}\}\ \text{or}\
\bar j\ge\max\{r_t,r_{\bar t}\}
&\text{if }\mu\equiv\bar\mu\pmod2,\\
\min\{r_t,r_{\bar t}\}\le\bar j<\max\{r_t,r_{\bar t}\}
&\text{otherwise}.
\end{cases}
\]
Denote these (possibly empty) intervals by $I_1$ and $I_2$.
Thus,
\[
\norm{y_{\bar j}^{\bar\mu}(r_{\bar t})
-y_{\bar j}^\mu(r_t)}_1
=
\begin{cases}
1-(-1)^{\epsilon_{\bar j}^i+\epsilon_{\bar j}^{i'}}
&\bar j\in I_1\cup I_2,\\
1 &\text{otherwise},
\end{cases}
\]
where
$i=\left\lfloor\frac{\mu+\mathbf{1}_{\bar j<r_t}}2\right\rfloor$
and
$i'=\left\lfloor\frac{\bar\mu+\mathbf{1}_{\bar j<r_{\bar t}}}2\right\rfloor$
are distinct and independent of $\bar j$ on each of $I_1$ and $I_2$.\\
\noindent
We first show that for $i\neq i'$ and every interval $I\subseteq\{0,\ldots,15m^2-1\}$
\begin{equation}\label{eq:arithmetic-interval-sum}
\left|\sum_{\bar j\in I}(-1)^{\epsilon_{\bar j}^i+\epsilon_{\bar j}^{i'}}\right|
\le2^{d+1}.
\end{equation}
Since $15m^2<p^2\le p2^d$, we can extend
the definition of $\epsilon_{\bar j}^i$ in item~$(i)$
to $0\le\bar j<p2^d$.
By item~$(i)$, $(a_i,b_i)\ne(a_{i'},b_{i'})$
and $u_{\bar j}<p$.
Since $p$ is prime, the congruence
$a_i+b_iv\equiv a_{i'}+b_{i'}v\pmod p$
has at most one solution $v\in\{0,\ldots,p-1\}$.
Denote this solution by $\bar v$, taking $\bar v=-1$ if no solution exists.
For $v\ne\bar v$, the residues of $a_i+b_iv$
and $a_{i'}+b_{i'}v$ modulo $p$
differ in some binary digit $k<d$.
Switching the $k$-th digit of $\bar j$ reverses the sign
$(-1)^{\epsilon_{\bar j}^i+\epsilon_{\bar j}^{i'}}$
without changing $v$.
Thus, for $v\ne\bar v$,
\[
\sum_{\bar j:u_{\bar j}=v}
(-1)^{\epsilon_{\bar j}^i+\epsilon_{\bar j}^{i'}}=0
\quad\text{and}\quad
\left|\sum_{\bar j\in I:u_{\bar j}=v}
(-1)^{\epsilon_{\bar j}^i+\epsilon_{\bar j}^{i'}}\right|
\le 2^{d-1}.
\]
Since $I$ is an interval, $0<|\{\bar j\in I:u_{\bar j}=v\}|<2^d$ for at most two values of $v$.
Moreover, $|\{\bar j\in I:u_{\bar j}=\bar v\}|\le2^d$.
Thus, \eqref{eq:arithmetic-interval-sum} holds.
Summing over $\bar j$ and applying \eqref{eq:arithmetic-interval-sum} to $I_1$ and $I_2$ gives
\[
\norm{x^{3m\bar\mu+\bar t}-x^{3m\mu+t}}_1
\ge\norm{y^{\bar\mu}(r_{\bar t})-y^\mu(r_t)}_1 \ge 15m^2-2^{d+2}.
\]
Since $2(4m-t)+(2m+3+2t)=10m+3$,
\[
(4m-t)(2m+3+2t)
\le (10m+3)^2 /8<(25m^2+16m)/2.
\]
One can check that $15m^2-2^{d+2}\ge (25m^2+16m)/2$:
for $12\le m\le15$, $d=6$;
for $16\le m\le31$, $d=7$;
and for $m\ge32$, Bertrand's postulate gives
$2^{d+2}<8p<64m\le (5m^2-16m)/2$. Therefore,
\[
\norm{x^{3m\bar\mu+\bar t}-x^{3m\mu+t}}_1
>(4m-t)(2m+3+2t),
\]
which implies \eqref{eq:arithmetic-comparison}.
Thus $c_m$ satisfies $(\mathrm{LO}_{s_m})$, so $s_m$ is an MRA sequence.
\end{proof}

\begin{remark}
If $2^d\mid j$, then $\epsilon_j^i=0$ for every $i$, so $y_j^\mu\in\{(0,0),(1,0)\}$ for every $\mu$.
Moreover, $x^i_{30m^2+1}=x^i_{30m^2+2}=0$ for $0\le i\le T_m$. 
Hence at least $\lceil15m^2/2^d\rceil+2$ coordinates are zero, and deleting them preserves
all MRA comparisons. The same $T_m$ augmentations can therefore
be achieved in dimension $90m^2+\lfloor\log_2m\rfloor-1-\left\lceil\frac{15m^2}{2^d}\right\rceil$.
\end{remark}

\begin{proposition}\label{cor:lower-all-n}
For $n\ge 2^{14}$, there exists an instance on which MRA makes at least $n^{3/2}/10$ augmentations.
\end{proposition}
\begin{proof}
Let $\bar m$ be the integer such that $90(\bar m-1)^2-\bar m+1\le n<90\bar m^2-\bar m$, and 
let $\bar n=n-30\bar m^2-\lfloor\log_2\bar m\rfloor-1$.
Note that $x^i_j=0$ for $0\le i\le3\bar m\lfloor\bar n/2\rfloor$ and
$30\bar m^2<j\le90\bar m^2-2\lfloor\bar n/2\rfloor$.
Deleting these coordinates (except one if $\bar n$ is odd) from $c_{\bar m}$ and $x^i$ for $0\le i\le3\bar m\lfloor\bar n/2\rfloor$ gives an MRA sequence in dimension $n$ with $3\bar m\lfloor\bar n/2\rfloor$ augmentations.
Note that $2\lfloor\bar n/2\rfloor>n-31\bar m^2$. Moreover, $n\ge2^{14}$ gives $77\bar m^2<n<90\bar m^2$.
One can check that
$3\bar m\lfloor\bar n/2\rfloor >3{\bar m}(n-31\bar m^2)/2>n^{3/2}/10$.
\end{proof}

\begin{proposition}\label{cor:lower-all-dimensions}
For any $n$, there exists an instance on which MRA makes at least $n^{3/2}/86$ augmentations.
\end{proposition}
\begin{proof}
By \cref{cor:lower-all-n}, we can assume that $n<2^{14}$.
For $10\le n<2^{14}$, respectively $1\le n<10$, the bound follows from \cref{cor:linear-lower}, respectively from $A(n)\ge n$.
\end{proof}

\begin{proposition}\label{prop:lower-tiebreaking}
For $m\ge12$, let $S_m=\{x^0,\ldots,x^{T_m}\}$ with objective $c_m$.
MRA starting at $x^0$ makes at least $T_m/2$ augmentations, regardless of tie-breaking.
\end{proposition}
\begin{proof}
In the proof of \cref{thm:lower}, \eqref{eq:arithmetic-comparison} is strict in
Steps 3(b) and 3(c), and in Step 3(a) whenever $\bar t\ge t+3$.
Thus, every maximum-ratio augmentation from $x^i$ leads to $x^{i+1}$ or possibly $x^{i+2}$.
Consequently, every MRA sequence starting at $x^0$ is a subsequence of $s_m$ with consecutive indices differing by at most two, and therefore makes at least $T_m/2$ augmentations.
\end{proof}

\begin{proposition}
For any $n$, there exists an instance on which MRA makes more than $n^{3/2}/128$ augmentations, regardless of tie-breaking.
\end{proposition}
\begin{proof}
For $n\ge2^{14}$, consider the sequence and associated objective vector constructed in the proof of
\cref{cor:lower-all-n}. 
Since deleting coordinates that are zero throughout the sequence preserves all augmentation ratios, every maximum-ratio
augmentation advances by at most two positions.
Thus, MRA makes more than $n^{3/2}/20$ augmentations, regardless of tie-breaking.
For $n<2^{14}$, the simplex instance of \citet*{DezaPokuttaPournin2024} with $c=(1,2,\ldots,n)$ gives exactly $n$ augmentations; that is, more than $n^{3/2}/128$ augmentations, regardless of tie-breaking.
\end{proof}

\section{A $3n^2\ln n/2$ upper bound and related results}\label{sec:upper}
We recall \cref{cor:gap-count} and establish \cref{lem:compression}, a coefficient reduction similar to the result of \citet*{Chubanov2021}.

\begin{restatable}[\citet*{LeBodic2018}]{proposition}{mraGapCount}\label{cor:gap-count}
For integer $c$, every MRA sequence has at most
$\left\lceil n\ln\norm c_\infty\right\rceil+n$ augmentations.
\end{restatable}

\begin{restatable}{proposition}{mraCompression}\label{lem:compression}
Every MRA sequence admits an integral objective vector with infinity norm at most $n^{(3n-2)/2}$.
\end{restatable}
\begin{proof}
Let $s=(x^0,\ldots,x^k)$ be an MRA sequence with associated objective $\gamma$.
We may assume $k\ge1$.
By the symmetries of the $0/1$ cube, we may assume $\gamma\ge0$, and thus intersect $(\mathrm{LO}_s)$ with the nonnegative orthant and minimize $c_1+c_2+\ldots+c_n$.
This linear optimization attains its minimum at a nonzero vertex $\gamma^*$, where $n$ linearly independent constraints are satisfied with equality.
The normal vectors of the first $k$ inequalities defining $(\mathrm{LO}_s)$ are differences of $0/1$ vectors. The remaining inequalities have the form
$\norm{x^j-x^i}_1(x^{i+1}-x^i)
-\norm{x^{i+1}-x^i}_1(x^j-x^i)$.
Since $x^{i+1}_h-x^i_h$ and $x^j_h-x^i_h$ have the same sign
whenever both are nonzero, every normal vector of the inequalities defining $(\mathrm{LO}_s)$ has infinity norm at most $n$.
The additional nonnegativity constraints have unit normals.
Consequently, there exist a nonsingular $n\times n$ matrix $A$ with integer entries of absolute value at most $n$ and $b\in\{0,1\}^n$ such that $A\gamma^*=b$.
By Cramer's rule, $\tilde\gamma=|\det A|\gamma^*$ is integer.
Hadamard's inequality gives $\norm{\tilde\gamma}_\infty \le n^{(3n-2)/2}$.
Since $\gamma^*$ satisfies $(\mathrm{LO}_s)$ and $|\det A|\ge1$, so does $\tilde\gamma$.
\end{proof}

\begin{restatable}{theorem}{mraUpper}\label{thm:upper}
For $n\ge2$, MRA makes at most $3n^2\ln n/2$ augmentations.
\end{restatable}
\begin{proof}
Since $A(n)=n$ for $n\le4$, assume $n\ge5$.
Let $s=(x^0,\ldots,x^{A(n)})$ be a sequence attaining $A(n)$.
By \cref{lem:compression}, $s$ admits an integral objective $\tilde\gamma$ with
$\norm{\tilde\gamma}_\infty\le n^{(3n-2)/2}$.
By \cref{cor:gap-count}, $A(n)\le \left\lceil n\ln\norm{\tilde\gamma}_\infty\right\rceil+n
\le3n^2\ln n/2$. 
\end{proof}

For bounds depending on \(\norm c_\infty\), we restrict to integer $c$ since positive rescaling of a real objective preserves MRA sequences while making $\norm c_\infty$ arbitrarily small. Given an integer $\kappa$, let $A(n,\kappa)$ denote the maximum number of MRA augmentations with integer $c$ and $\log_2\norm c_\infty\le\kappa$.

\begin{proposition}\label{rem:joint-lower}
For any $n$ and positive integer $\kappa\le n$, there exists an instance with integer $c$ and $\log_2\norm c_\infty\le\kappa$ on which MRA makes at least $n\sqrt{\kappa}/86$ augmentations.
\end{proposition}
\begin{proof}
If $n\ge\kappa\ge2^{14}$, the instance in the proof of \cref{cor:lower-all-n} applied in dimension
$\kappa$ gives more than $\kappa^{3/2}/10$ augmentations with $\log_2\norm c_\infty\le\kappa$. 
Note that the infinity norm of the objective vector of a Cartesian product is the maximum of the infinity
norms of the objective vectors of its factors.
Thus, by \cref{lem:productsN}, appending zero coordinates if needed, 
we obtain $A(n,\kappa)>\lfloor n/\kappa\rfloor\kappa^{3/2}/{10}
\ge n\sqrt{\kappa}/{20}$. 
If $2^{14}>\kappa \ge 18$, \cref{cor:linear-lower} gives $A(n,\kappa)\ge3n/2>n\sqrt{\kappa}/86$.
If $\kappa<18$, the simplex instance of
\citet*{DezaPokuttaPournin2024} with $c=\mathbf1$ admits an MRA sequence of $n$ augmentations.
Thus, $A(n,\kappa)\ge n\ge n\sqrt{\kappa}/86$.
\end{proof}

\begin{proposition}
Let $A_k(n)$ denote the maximum number of MRA augmentations over $S\subseteq\{0,\ldots,k\}^n$ where $n\ge2$, and $A_k(n,\kappa)$ the same quantity for integer $c$ and $\log_2\norm c_\infty\le\kappa\le n$. One can check that the case $k=1$ implies the following lower bounds while the upper bounds follow from \cref{thm:upper,cor:gap-count}:
\[
\frac{n^{3/2}}{86}<A_k(n)\le\frac32(kn)^2\ln(kn),
\qquad
\frac{n\sqrt{\kappa}}{86}<A_k(n,\kappa)\le\lceil kn\kappa\ln2\rceil+kn.
\]
\end{proposition}

\section{Approximate Maximum-Ratio Augmentation}\label{sec:approx-mra}
We initialize $\mu$ with $\mu_0=\norm c_\infty/2$.
At $x\in S$ and $\mu>0$, approximate MRA calls $y\in S\setminus\{x\}$ \emph{admissible} 
if $r(y;x)>\mu$, equivalently, if $c\cdot(y-x)-\mu\norm{y-x}_1>0$.
An \emph{augmentation oracle} returns any admissible point,
and \emph{no} if none exists.
An \emph{ArgMax oracle} returns a point maximizing
$c\cdot(y-x)-\mu\norm{y-x}_1$ over $y\in S$ if the maximum is positive, and \emph{no} otherwise.
In particular, ArgMax need not maximize $r(y;x)$.

An augmentation leaves $\mu$ unchanged. 
When the augmentation oracle returns \emph{no}, $\mu$ is halved unless optimality has been established. 
A separate query at $\mu=0$ can test optimality without performing an augmentation.
The sequence $(x^0,\ldots,x^k)$ is called an \emph{approximate MRA sequence}; 
halvings do not count as augmentations.

\begin{proposition}\label{prop:weak-replay}
Any MRA sequence is an approximate MRA sequence.
In particular, for $n\ge2^{14}$, there exists an approximate MRA sequence with at least $n^{3/2}/10$ augmentations.
\end{proposition}
\begin{proof}
At $x^t\ne x^k$, the MRA choice $x^{t+1}$ satisfies $r(x^{t+1};x^t)=\max_{y\in S\setminus\{x^t\}}r(y;x^t)>0$.
If $\mu\ge r(x^{t+1};x^t)$, the oracle returns \emph{no} and $\mu$ is halved. 
Otherwise, the augmentation oracle may return $x^{t+1}$.
Thus, the same sequence can be generated.
The lower bound follows from \cref{cor:lower-all-n}.
\end{proof}

Note that the first two augmentations of the
sequence $s_m$ constructed in the proof of
\cref{thm:lower} satisfy
$c_m\cdot(x^2-x^0)=2c_m\cdot(x^1-x^0)$ and $\norm{x^2-x^0}_1=2\norm{x^1-x^0}_1$.
If $x^1$ is admissible, then
\[
\begin{aligned}
c_m\cdot(x^2-x^0)-\mu\norm{x^2-x^0}_1
&=2\bigl(c_m\cdot(x^1-x^0)-\mu\norm{x^1-x^0}_1\bigr)\\
&>c_m\cdot(x^1-x^0)-\mu\norm{x^1-x^0}_1.
\end{aligned}
\]
Otherwise, $x^1$ is not admissible.
Thus, although this MRA sequence is an approximate MRA sequence by \cref{prop:weak-replay},
it is not an ArgMax MRA sequence.

\begin{proposition}\label{prop:weak-upper}
Any approximate MRA sequence has at most $5n^2\ln n$ augmentations for $n\ge2$.
\end{proposition}
\begin{proof}
Let $(x^0,\ldots,x^k)$ be an approximate MRA sequence.
We may assume $k\ge1$.
For $0\le t\le k$, at the current value of $\mu$,
$c\cdot(x^k-x^t)\le2n\mu$.
Initially this follows from $2\mu_0=\norm c_\infty$.
When $\mu$ is halved from $2\mu$ to $\mu$, a \emph{no} reply implies
$c\cdot(x^k-x^t)\le2\mu\norm{x^k-x^t}_1 \le2n\mu$.
An augmentation increases $c\cdot x^t$ without changing $\mu$, so the inequality is preserved.
Moreover, by admissibility of $x^{t+1}$, $c\cdot(x^{t+1}-x^t)>\mu\norm{x^{t+1}-x^t}_1\ge\mu$.
Thus, for $0\le t<k$,
\begin{equation}\label{eq:approx-inequalities}
 c\cdot(x^{t+1}-x^t)>0,\qquad
 c\cdot\bigl(2n(x^{t+1}-x^t)-(x^k-x^t)\bigr)>0.
\end{equation}
One can multiply $c$ by a sufficiently large positive
constant so that
\[
c\cdot(x^{t+1}-x^t)\ge1,\qquad
c\cdot\bigl(2n(x^{t+1}-x^t)-(x^k-x^t)\bigr)\ge1
\]
for $0\le t<k$.
The coefficient reduction in the proof of \cref{lem:compression} applies, with the constraint normals in \eqref{eq:approx-inequalities} bounded in infinity norm by $2n$ rather than $n$.
Hence there exists an integral objective vector $\tilde c$ satisfying
\eqref{eq:approx-inequalities} with $\norm{\tilde c}_\infty\le 2^{n-1}n^{(3n-2)/2}$. 
Note that $\tilde c$ is introduced only to bound
the number of augmentations of $(x^0,\ldots,x^k)$,
not to generate it by approximate MRA.
Since $\tilde c\cdot(x^k-x^0)\le n\norm{\tilde c}_\infty$ and $\tilde c$ satisfies
\eqref{eq:approx-inequalities},
\[
\tilde c\cdot(x^k-x^{t+1})
<\left(1-\frac1{2n}\right)
\tilde c\cdot(x^k-x^t).
\]
Let $t=\lceil2n\ln\norm{\tilde c}_\infty\rceil$.
If $t\le k$, then $\tilde c\cdot(x^k-x^t)\le n$.
By \eqref{eq:approx-inequalities} and the integrality of $\tilde c$, every subsequent augmentation increases $\tilde c\cdot x$ by at least $1$.
Thus, at most $n$ further augmentations are possible.
Hence
\[
k\le
\left\lceil
2n\ln\bigl(2^{n-1}n^{(3n-2)/2}\bigr)
\right\rceil+n
\le5n^2\ln n.
\]
\end{proof}

\begin{remark}
An ArgMax oracle makes at most one augmentation
at each value of $\mu$.
Indeed, if $x^{t+1}$ maximizes
$c\cdot(y-x^t)-\mu\norm{y-x^t}_1$ over $y\in S$,
then for every $y\in S$,
\[
c\cdot(y-x^{t+1})
\le \mu\bigl(\norm{y-x^t}_1
-\norm{x^{t+1}-x^t}_1\bigr)
\le \mu\norm{y-x^{t+1}}_1.
\]
Thus, no further augmentation is admissible
at the same value of $\mu$.
\end{remark}

\section*{Acknowledgments}
\ifmraanonymous\else
This research was conducted in the context of the Agentic AI for Mathematics (EF-LiOpt-3) project at the Berlin Mathematics Research Center MATH$^+$ (EXC-2046/2, project ID 390685689), funded by the Deutsche Forschungsgemeinschaft (DFG, German Research Foundation) under Germany's Excellence Strategy. This work has been partially supported by OpenAI's Academic Researchers program and by the Natural Sciences and Engineering Research Council of Canada Discovery (Grant program number RGPIN2026-06553).
\fi
\ifmralncs
\else
\fi

\end{document}